\documentclass[11pt,a4paper]{article}
\usepackage{amsmath,amssymb,amsthm}

\providecommand{\href}[2]{#2}

\numberwithin{equation}{section}
\newtheorem{theorem}{Theorem}[section]
\newtheorem{lemma}[theorem]{Lemma}
\newtheorem{corollary}[theorem]{Corollary}
\newtheorem{proposition}[theorem]{Proposition}
\theoremstyle{remark}\newtheorem{remark}[theorem]{Remark}
\newcommand{\tr}{\operatorname{Tr}}
\newcommand{\hs}{\operatorname{Tr}_{\mathrm{HS}}}
\newcommand{\norm}[1]{\lVert #1\rVert}
\newcommand{\ket}[1]{\lvert #1\rangle}
\newcommand{\bra}[1]{\langle #1\rvert}
\newcommand{\prj}[1]{\ket{#1}\!\bra{#1}}
\newcommand{\sep}{\mathrm{SEP}}
\newcommand{\T}{T_{\mathrm{sep}}}
\newcommand{\EI}{E_I}
\newcommand{\Es}{E_{\mathrm{sq}}}
\newcommand{\gap}{\Delta}
\newcommand{\db}{D_{\mathrm{bin}}}
\newcommand{\dm}{D_{\mathrm{M}}}
\newcommand{\dpb}{D_{\mathrm{bin}}^{+}}
\newcommand{\Q}{\mathsf{QMA}}
\newcommand{\Qt}{\mathsf{QMA}(2)}
\newcommand{\vecm}{\operatorname{vec}}
\newcommand{\Ex}{\mathbb E}
\newcommand{\N}[2]{\mathcal N_{#1}(#2)}
\newcommand{\ax}[1]{\href{https://arxiv.org/abs/#1}{arXiv:#1}}

\title{Conditional Entanglement of Mutual Information\\
       is Dimension-Independent Faithful}
\author{
Dong Yang$^{1,2}$\\[6pt]
    {\small $^{1}$Shenzhen Institute for Quantum Science and Technology,Shenzhen 518048, China}\\
    {\small $^{2}$International Quantum Academy, Shenzhen 518048, China}
}

\date{24 December 2026}

\begin{document}
\maketitle

\begin{abstract}
Let $T$ denote half the trace-norm distance from a bipartite state $\rho$ to the separable set. We prove that the conditional entanglement of mutual information in bits satisfies $\EI(\rho)\ge T^2/\ln 2$. The constant is optimal uniformly in dimension. In fact, $2\EI$ dominates the measured relative entropy of entanglement with unrestricted measurements. The main step is a weighted Hilbert--Schmidt inequality which retains the two auxiliary marginals in the definition of $\EI$. Its proof combines a cyclic trace identity for completely positive maps with a tensor-power theorem of Nilsson. We compute $\EI$ on the normalized antisymmetric projector and on an interval of Werner states. The ratio to squashed entanglement on the antisymmetric state is asymptotic to $(\ln 2)d/4$. For repeated binary tests we bound both the mean score and the probability of exceeding a threshold in terms of the total $\EI$ of the input. At product value $1/2$ the resulting asymptotic tradeoff is sharp. We also explain how the bound completes the entanglement-measure argument of Aaronson et al.\ for reducing multiple unentangled witnesses to two.
\end{abstract}

\section{Introduction}
The trace distance to the separable states tests entanglement against arbitrary global measurements. Many useful lower bounds on entanglement measures instead involve measurements subject to a locality constraint. Passing from such a bound to trace distance can cost a factor depending on the local dimensions. This distinction affects both the geometry of entanglement and the soundness of verification protocols with unentangled proofs.

Yang, Horodecki and Wang \cite{YHW} introduced the conditional entanglement of mutual information
\begin{equation}\label{def}
 \EI(\rho_{AB})=\tfrac12\inf_{\omega_{AB}=\rho_{AB}}\gap(\omega),
 \qquad \gap(\omega)=I(AC:BD)_\omega-I(C:D)_\omega .
\end{equation}
The infimum ranges over extensions to arbitrary finite systems $C,D$. The definition imposes no upper bound on either auxiliary dimension. We use the von Neumann entropy $S$, mutual information $I(U:V)=S(U)+S(V)-S(UV)$ and logarithms to base two unless indicated by $\ln$.

Wilde \cite{Wilde} established faithfulness by local recovery. Berta and Tomamichel \cite[Theorem 9]{BT} gave a bound involving separably measured relative entropy. In their analysis of parallel repetition, Lancien and Winter \cite[Remark 4.7, Eq.~(14)]{LW} asked whether a dimension-independent square-root bound holds in the full trace norm. Our first theorem gives the optimal coefficient.

Our bound compares $\EI$ with an optimization over arbitrary joint measurements. This form retains the dependence on the product value of a binary effect even when that value is exponentially small. Denote the separable states by $\sep(A:B)$ and set
\[
 \T(\rho)=\min_{\sigma\in\sep(A:B)}\tfrac12\norm{\rho-\sigma}_1 .
\]
\begin{theorem}[Quantitative faithfulness]\label{main}
For every bipartite state $\rho$,
\begin{equation}\label{mainbound}
 2\EI(\rho)\ \ge\ \inf_{\sigma\in\sep(A:B)}\dm(\rho\Vert\sigma)
 \ \ge\ \frac{2}{\ln 2}\,\T(\rho)^2 ,
\end{equation}
where $\dm$ is the supremum of the classical relative entropy over all finite POVMs. In particular,
\begin{equation}\label{fullnorm}
 \min_{\sigma\in\sep(A:B)}\norm{\rho-\sigma}_1
 \le 2\sqrt{(\ln 2)\EI(\rho)}.
\end{equation}
The coefficient $2\sqrt{\ln 2}$ cannot be decreased uniformly in dimension.
\end{theorem}

The factor $1/2$ linking $\EI$ to measured relative entropy is also sharp. The same family of states establishes both optimality statements. In Eq.~\eqref{mainbound} the comparison state is chosen before the measurement is optimized.

\subsection{Why the two auxiliary systems matter}
The elementary bound $I(A:B)\ge 2\T(\rho)^2/\ln 2$ follows by comparing $\rho$ with $\rho_A\otimes\rho_B$. Applying it on $AC:BD$ leaves the subtraction of $I(C:D)$ in \eqref{def} unresolved. That term can be arbitrarily large even with $A,B$ fixed. In Sect.~\ref{weighted} we establish a matrix inequality in which a test on $CD$ retains its actual reference weight. In Sect.~\ref{entropy} we choose that test on many copies to recover the entire subtracted term. The two limits are taken with the extension fixed.

The tensor input is the equal-factor case of Nilsson's theorem on two-copy product tests \cite{Nil}. His theorem already implies dimension-independent parallel repetition. Appendix~\ref{app} supplies a proof of the tensor statement used here, following his argument. The additional step for \eqref{mainbound} is to control the auxiliary systems even when the local reference states correlate $A$ with $C$ and $B$ with $D$.

\subsection{Consequences and related results}
Write $\alpha_d$ for the normalized antisymmetric projector in local dimension $d$. We obtain
\begin{equation}\label{alphaintro}
 \EI(\alpha_d)=\tfrac12\log\frac{2d}{d-1}.
\end{equation}
Section~\ref{werner} gives the full interval of Werner parameters covered by our argument. Qiu, Han and Gu \cite[Theorem 3]{QHG} proved an unbounded separation between $\EI$ and squashed entanglement, with a ratio at least of order $d/\log d$ on $\alpha_d$. Equation~\eqref{alphaintro} and the estimates of Christandl, Schuch and Winter \cite{CSW} and Wilde \cite{PPT} determine the leading term of that ratio. We also obtain separation at fixed nonzero noise in a family of full-rank Werner states.

Sections~\ref{applications} and~\ref{qma} concern verification. For a test of product value at most $s$ and an arbitrary input of $n$ pairs, we bound the mean score and the threshold probability by the total $\EI$ across the two messages. This gives a quantitative extension of Nilsson's repetition theorem. In the standard unentangled model we verify the hypotheses needed for the sampling argument of Aaronson, Beigi, Drucker, Fefferman and Shor \cite{ABDFS}. Harrow and Montanaro \cite{HM} proved the resulting class equality by the product test.

\section{Preliminaries and the two-copy test}\label{pre}
All Hilbert spaces are complex and finite dimensional. We identify operators that differ only by the canonical reordering of labelled factors. For $X\ge0$ on $AB$ define
\begin{equation}\label{gh}
 h(X)=\max_{\sigma\in\sep(A:B)}\tr X\sigma,\qquad
 g(X)=\sqrt{h_{AA':BB'}(X\otimes\overline X)} .
\end{equation}
The bar denotes complex conjugation in a local product basis. The maximum defining $h$ is attained on a pure product vector. In $g$ the two copies within each laboratory may be entangled. We use $\norm{Z}_2=(\tr Z^\dagger Z)^{1/2}$ and $\vecm Z=\sum_{ij} Z_{ij}\ket i\ket j$.

\begin{lemma}[Two-copy estimates]\label{two}
For every positive semidefinite $X$,
\begin{align}
 g(X)^2 &= \max_{\norm{U}_2=\norm{V}_2=1}
 \tr X(U\otimes V)X(U\otimes V)^\dagger,\label{vec}\\
 h(X)&\le g(X)\le \sqrt{h(X^2)},\qquad
 g(X^{\otimes m})=g(X)^m\quad(m\ge1).\label{pow}
\end{align}
In \eqref{vec} it suffices to take $U,V$ positive semidefinite. The power identity is due to Nilsson \cite[Theorem 1]{Nil}.
\end{lemma}
\begin{proof}
Every unit product vector on the doubled cut is the vectorization of a product $L=U\otimes V$ as in \eqref{vec}. Its expectation is $\tr XLXL^\dagger$. If $L=WD$ is a product polar decomposition, with the partial isometries extended to local unitaries, then
\[
 \tr XLXL^\dagger
 =\tr (D^{1/2} W^\dagger X W D^{1/2})(D^{1/2} X D^{1/2}).
\]
Hilbert--Schmidt Cauchy--Schwarz bounds this by the geometric mean of the objectives at $WDW^\dagger$ and $D$. Both are positive products with the prescribed norms.

Testing with an optimizer for $h(X)$ and its conjugate gives the lower bound in \eqref{pow}. For the upper bound use
$2X\otimes\bar X\le X^2\otimes I+I\otimes\bar X^2$ and take product expectations on $AA':BB'$. Both single-copy marginals are product states. The proof of the power identity is given in Appendix~\ref{app}.
\end{proof}

\subsection{Elementary properties of the measure}
We record the properties of \eqref{def} used below \cite{YHW}. Data processing gives $\gap\ge0$, while trivial auxiliaries give $2\EI\le I(A:B)$. Pure states have $\EI=S(A)$ because every extension factors. A separable decomposition can be recorded in both auxiliaries, giving $\EI=0$. More generally, recording the index of a mixture of near-optimal extensions on both sides proves convexity since the entropy of the record cancels in the difference.

For any extension of $A_1A_2:B_1B_2$, insert $I(A_2 C:B_2 D)$ between the two terms in \eqref{def}. Each difference is at least twice the conditional entanglement of the corresponding pair. Thus
\begin{equation}\label{ssa}
 \EI(A_1A_2:B_1B_2)\ge\EI(A_1:B_1)+\EI(A_2:B_2).
\end{equation}
For product inputs the reverse inequality follows by tensoring near-optimal extensions. None of these arguments requires attainment of the infimum.

\section{A weighted inequality for extensions}\label{weighted}
For a density operator $\theta$ set
$\N{\theta}{H}=\norm{\theta^{1/4}H\theta^{1/4}}_2$.
If $\theta=\alpha_A\otimes\beta_B$, then $\N{\theta}{X}\le g(X)$ by taking $U=\sqrt\alpha$, $V=\sqrt\beta$ in \eqref{vec}. We need the following extension with a nontrivial second test.

\begin{theorem}[Weighted two-copy inequality]\label{weightthm}
Let $\theta=\alpha_{AC}\otimes\beta_{BD}$ and $\zeta=\alpha_C\otimes\beta_D$. For $X\ge0$ on $AB$ and $Y\ge0$ on $CD$,
\begin{equation}\label{keep}
 \N{\theta}{X\otimes Y}\le g(X)\,\N{\zeta}{Y}.
\end{equation}
For each fixed $X$ the constant $g(X)$ is optimal uniformly over these reference states.
\end{theorem}

\begin{proof}
We may assume $\alpha,\beta$ invertible by approximation. We first write the squared ratio as a Rayleigh quotient. Put
\[
 R=\zeta^{-1/4},\quad Z=\zeta^{1/4}Y\zeta^{1/4},\quad
 W=(\sqrt X\otimes R)\sqrt\theta(\sqrt X\otimes R).
\]
Then $Y=RZR$. Cyclicity of the trace gives
\begin{align}
 \N{\theta}{X\otimes Y}^2
 &=\tr[(X\otimes Y)\sqrt\theta(X\otimes Y)\sqrt\theta]\notag\\
 &=\tr[(I\otimes Z)W(I\otimes Z)W]
 =\tr Z\Phi_W(Z),\label{quad}
\end{align}
where $\Phi_W(U)=\tr_{AB}[W(I\otimes U)W]$. Since $\N{\zeta}{Y}=\norm Z_2$, it is enough to bound $\norm{\Phi_W}_{2\to2}$.

\smallskip\noindent\emph{A trace formula.}
For any $P\ge0$ on $H\otimes K$ set $P_{ij}=(\bra i\otimes I)P(\ket j\otimes I)$, using an orthonormal basis on $H$. On the Hilbert space of matrices on $K$ define
\[
 \Phi_P(U)=\tr_H[P(I\otimes U)P]=\sum_{i,j}P_{ij}U P_{ij}^\dagger.
\]
This map is completely positive. As an operator on Hilbert--Schmidt space it is also positive semidefinite, since
\[
 \langle U,\Phi_P(U)\rangle_{\mathrm{HS}}
 =\norm{P^{1/2}(I\otimes U)P^{1/2}}_2^2 .
\]
In particular its operator norm is its largest eigenvalue. For $m\ge1$ define a matrix on $H^{\otimes m}$ by
\[
 [C_m(P)]_{\mathbf i,\mathbf j}
 =\tr_K(P_{i_1j_1}\cdots P_{i_mj_m}).
\]
The trace of the superoperator $U\mapsto LUL^\dagger$ is $|\tr L|^2$, as is seen in the matrix-unit basis. The Kraus operators of $\Phi_P^m$ are precisely the ordered products in $C_m(P)$. Thus
\begin{equation}\label{cycle}
 \norm{\Phi_P}_{2\to2}^m\le \hs(\Phi_P^m)=\norm{C_m(P)}_2^2 .
\end{equation}
The argument does not require $C_m(P)$ to be Hermitian.

\smallskip\noindent\emph{Local normalization.}
Define the two positive matrices
\begin{align*}
 K_A&=(I_A\otimes\alpha_C^{-1/4})\sqrt{\alpha_{AC}}
                 (I_A\otimes\alpha_C^{-1/4}),\\
 K_B&=(I_B\otimes\beta_D^{-1/4})\sqrt{\beta_{BD}}
                 (I_B\otimes\beta_D^{-1/4}).
\end{align*}
The transfer map on $C$ has a positive definite fixed point,
\begin{equation}\label{fixed}
 \Phi_{K_A}(\sqrt{\alpha_C})
 =\alpha_C^{-1/4}(\tr_A\alpha_{AC})\alpha_C^{-1/4}
 =\sqrt{\alpha_C}.
\end{equation}
Conjugating the map by $\mathcal S(U)=\alpha_C^{1/4}U\alpha_C^{1/4}$ makes $\mathcal S^{-1}\Phi_{K_A}\mathcal S$ unital and positive. It contracts the operator norm on Hermitian matrices by preservation of the order interval $[-I,I]$. All eigenvalues are real and nonnegative by the preceding Hilbert--Schmidt argument. Each admits a Hermitian eigenmatrix by taking the real or imaginary Hermitian part. Hence all eigenvalues lie in $[0,1]$. The same proof applies to $K_B$. Writing $d_C=\dim C$ and $d_D=\dim D$ we get
\begin{equation}\label{local}
 \norm{C_m(K_A)}_2^2\le d_C^2,\qquad
 \norm{C_m(K_B)}_2^2\le d_D^2
\end{equation}
from the trace equality in \eqref{cycle}.

\smallskip\noindent\emph{Closing the auxiliary indices.}
Write $X_m=X^{\otimes m}$ and $V_m=C_m(K_A)\otimes C_m(K_B)$. Since
$W=(\sqrt X\otimes I)(K_A\otimes K_B)(\sqrt X\otimes I)$,
\begin{equation}\label{closing}
 C_m(W)=\sqrt{X_m}\,V_m\sqrt{X_m}.
\end{equation}
Indeed, the $ij$ block of $W$ is the sum of
$(\sqrt X)_{i,ab}(\sqrt X)_{a'b',j}(K_A)_{aa'}\otimes(K_B)_{bb'}$
over $a,b,a',b'$. In a product of $m$ such blocks, the trace over $CD$ is the product of the two local traces taken in the same order. The scalar coefficients give the outer factors in \eqref{closing}. Now \eqref{vec}, \eqref{pow}, \eqref{cycle} and \eqref{local} imply
\begin{align*}
 \norm{\Phi_W}_{2\to2}^m
 &\le \norm{C_m(W)}_2^2
 =\tr X_m V_m X_m V_m^\dagger\\
 &\le g(X_m)^2\norm{V_m}_2^2
 \le g(X)^{2m}d_C^2 d_D^2 .
\end{align*}
Take $m$-th roots and let $m\to\infty$ at fixed $C,D$. Inserting the resulting bound in \eqref{quad} proves \eqref{keep}. For optimality, take $C,D$ trivial, $Y=1$, and choose $\alpha=U^2$, $\beta=V^2$ from a positive maximizing pair in \eqref{vec}.
\end{proof}

\section{Subtracting the auxiliary mutual information}\label{entropy}
Our central estimate strengthens the bound obtained by testing the distance from the separable set.
\begin{theorem}[Logarithmic test inequality]\label{logtest}
For every extension $\omega_{ACBD}$ of $\rho_{AB}$ and every $X>0$ on $AB$,
\begin{equation}\label{bridge}
 \tfrac12\gap(\omega)\ge \tr\rho\log X-\log g(X).
\end{equation}
Consequently the same lower bound holds for $\EI(\rho)$.
\end{theorem}

\begin{proof}
First suppose $\omega>0$. Let
\[
 \eta=\omega_{CD},\qquad \theta=\omega_{AC}\otimes\omega_{BD},
 \qquad \zeta=\omega_C\otimes\omega_D.
\]
With $D(\xi\Vert\sigma)=\tr\xi(\log\xi-\log\sigma)$ we have
\begin{equation}\label{diff}
 \gap(\omega)=D(\omega\Vert\theta)-D(\eta\Vert\zeta).
\end{equation}
For a positive definite test $H$ the entropy variational principle gives
\begin{equation}\label{gibbs}
 D(\omega\Vert\theta)\ge 2\tr\omega\log H-2\log\N{\theta}{H}.
\end{equation}
Here are details of the trace inequality in this step. Nonnegativity of relative entropy to the normalized operator $2^{\log\theta+2\log H}$ reduces \eqref{gibbs} to
$\tr 2^{\log\theta+2\log H}\le\N{\theta}{H}^2$.
Put $A=\sqrt\theta$ and $B=H$. If $A^{1/2}BA^{1/2}\le u I$ then $B\le u A^{-1}$ and operator monotonicity gives $\log A+\log B\le (\log u)I$. Apply this observation to each exterior power of $A,B$. The logarithm of an exterior power acts as the sum of the individual logarithms on the antisymmetric tensor space. Thus every top-$k$ eigenvalue sum of $\log A+\log B$ is bounded by the corresponding sum for $\log(A^{1/2}BA^{1/2})$. The total sums agree by determinants. Convexity of $x\mapsto2^{2x}$ and majorization give
\[
 \tr 2^{2(\log A+\log B)}\le \tr(A^{1/2}BA^{1/2})^2=\N{\theta}{H}^2.
\]

Apply \eqref{gibbs} on $n$ copies with $H=X^{\otimes n}\otimes Y_n$ for any $Y_n>0$ on $C^nD^n$. Denote tensor powers by subscripts $n$. Theorem~\ref{weightthm} and \eqref{pow} give
\begin{equation}\label{block}
 \tfrac n2D(\omega\Vert\theta)\ge
 n(\tr\rho\log X-\log g(X))+
 \tr\eta_n\log Y_n-\log\N{\zeta_n}{Y_n}.
\end{equation}
It remains to preserve the full second term in \eqref{diff}. Pinch $\eta_n$ in the eigenspaces of $\zeta_n$, writing
\[
 \widehat\eta_n=\sum_{j=1}^{v_n}P_j\eta_n P_j,\qquad
 Y_n=\widehat\eta_n^{1/2}\zeta_n^{-1/2},
\]
where $P_j$ correspond to the distinct eigenvalues. Because $\widehat\eta_n$ commutes with $\zeta_n$, this choice gives
\[
 \N{\zeta_n}{Y_n}=1,\qquad
 \tr\eta_n\log Y_n=\tfrac12D(\widehat\eta_n\Vert\zeta_n).
\]
The second equality uses invariance of the expectation of every block diagonal operator under pinching. Cauchy--Schwarz applied to $\sum_j\eta_n^{1/2}P_j v$ gives $\eta_n\le v_n\widehat\eta_n$. Therefore
\[
 nD(\eta\Vert\zeta)-D(\widehat\eta_n\Vert\zeta_n)
 =D(\eta_n\Vert\widehat\eta_n)\le\log v_n.
\]
Counting the multiplicities of the eigenvalues of $\zeta$ in a tensor string gives $v_n\le(n+1)^{d_Cd_D}$. Divide \eqref{block} by $n$, send $n\to\infty$ and use \eqref{diff}. For singular $\omega$ mix it with a vanishing fraction of the maximally mixed state on the same space. Entropy is continuous in fixed dimension and $X$ stays fixed. Finally take the infimum over extensions.
\end{proof}

\begin{remark}
There is no interchange of an infimum with a nonuniform limit. For fixed $n$ the limit $m\to\infty$ in Theorem~\ref{weightthm} removes the dimensions of $C^n,D^n$. Only afterwards is $n$ sent to infinity. Both limits precede the infimum in \eqref{def}.
\end{remark}

\subsection{Unrestricted measured relative entropy}
We now prove the two inequalities in Theorem~\ref{main}. For states $\rho,\sigma$ write
\[
 \dm(\rho\Vert\sigma)=
 \sup_{(M_j)}D\big((\tr\rho M_j)_j\,\Vert\,(\tr\sigma M_j)_j\big).
\]
There is no separability restriction on the POVM effects $M_j$.

\begin{proof}[Proof of Theorem~\ref{main}, inequalities]
Taking $X=\sqrt H$ in \eqref{bridge} and using $g(\sqrt H)^2\le h(H)$, we obtain
\begin{equation}\label{maxmin}
 2\EI(\rho)\ge \sup_{H>0}\big\{\tr\rho\log H-\log h(H)\big\}.
\end{equation}
We spell out the minimax step, since an interchange in the wrong direction would give a weaker claim. Define
\[
 f(H,\sigma)=\tr\rho\log H+\frac{1-\tr\sigma H}{\ln 2}.
\]
For fixed $H>0$ the minimum of $f(aH,\sigma)$ over separable $\sigma$ is maximal at $a=1/h(H)$. The function $f$ is continuous, concave in $H$ by operator concavity of the logarithm, and affine in $\sigma$. The separable set is compact and convex. Scaling followed by Sion's theorem \cite{Sion} gives
\[
 \sup_{H>0}\{\tr\rho\log H-\log h(H)\}
 =\sup_{H>0}\min_{\sigma\in\sep} f(H,\sigma)
 =\inf_{\sigma\in\sep}\sup_{H>0} f(H,\sigma).
\]

The inner supremum is $\dm(\rho\Vert\sigma)$ \cite{BFT}. Indeed, spectral measurement of $H$ and the classical variational formula give one inequality. Conversely, for any POVM and positive numbers $x_j$, take $H=\sum_j x_j M_j$. Operator Jensen gives $\log H\ge\sum_j(\log x_j)M_j$ by compressing the diagonal operator with entries $x_j I$ by the isometry $v\mapsto\bigoplus_j\sqrt{M_j}v$. Optimizing the $x_j$ separately yields the classical relative entropy, including infinite values by limits. This proves the first inequality.

For each $\sigma$, measuring the positive spectral subspace of $\rho-\sigma$ gives a binary probability difference $\norm{\rho-\sigma}_1/2$. The binary relative entropy in bits satisfies
\begin{equation}\label{pinsker}
 \db(p\Vert q):=p\log\frac{p}{q}+(1-p)\log\frac{1-p}{1-q}
 \ \ge\ \frac{2(p-q)^2}{\ln 2}.
\end{equation}
For $0<q<1$ this follows by integrating the second derivative $1/[p(1-p)\ln 2]$ about $p=q$. We use the limiting conventions at the endpoints throughout. Taking the infimum over $\sigma$ proves \eqref{mainbound} and \eqref{fullnorm}. Sharpness is proved in Sect.~\ref{sharp}.
\end{proof}

\subsection{Two binary inequalities}
Set $\dpb(p\Vert q)=\db(p\Vert q)$ for $p>q$ and $0$ otherwise. For fixed $q$ this is convex and nondecreasing in $p$, and for fixed $p$ it is nonincreasing in $q$.
\begin{corollary}\label{binary}
For every effect $0\le M\le I$ and $p=\tr M\rho$,
\begin{align}
 2\EI(\rho)&\ge\dpb(p\Vert h(M)),\label{firstbin}\\
 \EI(\rho)&\ge\dpb(p\Vert g(M)).\label{secondbin}
\end{align}
\end{corollary}
\begin{proof}
Measuring $M,I-M$ in \eqref{mainbound} yields \eqref{firstbin}. To obtain \eqref{secondbin}, put $X=I+(z-1)M$ for $z\ge1$. The scalar chord inequality gives $\log X\ge (\log z)M$. Expansion on a doubled product vector gives
\begin{equation}\label{chord}
 g(X)^2\le 1+2(z-1)h(M)+(z-1)^2g(M)^2
 \le (1+(z-1)g(M))^2 .
\end{equation}
Apply \eqref{bridge} and use
\begin{equation}\label{dual}
 \sup_{z\ge1}\{p\log z-\log(1-q+qz)\}=\dpb(p\Vert q).
\end{equation}
For $0<q<p<1$ the optimizer is $p(1-q)/(q(1-p))$. At $p\le q$ take $z=1$, and at $p=1>q$ send $z$ to infinity. The case $q=0$ follows directly.
\end{proof}

\section{Exact values on Werner states}\label{werner}
Let $F$ exchange the two factors of $\mathbb C^d\otimes\mathbb C^d$, $d\ge2$, and put
\[
 P_\pm=\tfrac12(I\pm F),\qquad
 W_p=p\frac{P_-}{\tr P_-}+(1-p)\frac{P_+}{\tr P_+},\qquad
 q_d=\frac{\tr P_-}{d^2}=\frac{d-1}{2d}.
\]
We use the antisymmetric probability $p\in[0,1]$ to parametrize Werner states \cite{Werner}. In particular $W_1=\alpha_d$. Since $\langle ab|F|ab\rangle=|\langle a|b\rangle|^2$, $h(P_-)=1/2$. Twirling a product state by $U\otimes U$ gives $W_p$ with $p=(1-|\langle a|b\rangle|^2)/2$, since the two swap sectors are the irreducible summands. Thus $W_p$ is separable for $p\le1/2$. For $p\ge1/2$, comparison with $W_{1/2}$ and measurement of $P_-$ give
\begin{align}
 \T(W_p)&=p-1/2,\qquad
 \inf_{\sigma\in\sep}\dm(W_p\Vert\sigma)=\db(p\Vert 1/2),\label{witnesswerner}\\
 \tfrac12\db(p\Vert 1/2)&\le \EI(W_p)\le \tfrac12\db(p\Vert q_d).\label{squeeze}
\end{align}
For the measured upper bound, every POVM on the two sector mixtures is a stochastic postprocessing of the sector label. The upper bound on $\EI$ uses the trivial extension. Both marginals are maximally mixed and $I/d^2=W_{q_d}$.

\begin{theorem}\label{exact}
For every $d\ge2$ set $p_d=(d-1)(d+2)^2/(2d^3)$. Then
\begin{equation}\label{exactwp}
 \EI(W_p)=\tfrac12\db(p\Vert q_d)\quad(p_d\le p\le1),
 \qquad
 \EI(\alpha_d)=\tfrac12\log\frac{2d}{d-1}.
\end{equation}
More generally, for $p_d\le p\le1$, the minimum of $\EI(\rho)$ over $\tr P_-\rho\ge p$ is attained by $W_p$ and equals the first expression in \eqref{exactwp}.
\end{theorem}

\begin{proof}
We retain the exact two-copy norm in \eqref{bridge}. For $z\ge1$, the swap calculation in \cite[Sect.~2]{Nil} gives
\begin{equation}\label{swap}
 g(P_++zP_-)^2
 =\max\{(1+z)^2/4,\ 1-q_d+q_d z^2\}.
\end{equation}
For completeness write $X=P_++zP_-=aI-bF$, with $a=(z+1)/2$ and $b=(z-1)/2$. For $V=A\otimes B$ with $A,B\ge0$, $\norm A_2=\norm B_2=1$, expansion gives
\begin{align*}
 \tr XVXV
 &=a^2-2ab\tr A^2B^2+b^2(\tr AB)^2\\
 &\le a^2+(b^2-2ab/d)(\tr AB)^2.
\end{align*}
Here $\tr A^2B^2=\norm{AB}_2^2\ge (\tr AB)^2/d$ and $0\le\tr AB\le1$. Orthogonal rank-one projectors realize the first endpoint and $A=B=I/\sqrt d$ realizes the second. Lemma~\ref{two} proves \eqref{swap}.

For any state with antisymmetric probability at least $p$, \eqref{bridge} gives
\[
 2\EI(\rho)\ge 2p\log z-\log g(P_++zP_-)^2.
\]
At $p=1$ let $z\to\infty$. Since $q_d\ge1/4$ the resulting bound is $-\log q_d$. This includes $d=2$, where $p_d=1$. For $d>2$ the second branch in \eqref{swap} dominates for $z\ge(d+2)/(d-2)$. The optimizer
\[
 z=\sqrt{\frac{p(1-q_d)}{q_d(1-p)}}
\]
lies in that range precisely when $p\ge p_d$. Substitution yields $\db(p\Vert q_d)$ and \eqref{squeeze} proves equality.
\end{proof}

\subsection{Sharpness of the constants}\label{sharp}
\begin{proof}[Completion of the proof of Theorem~\ref{main}]
Fix $p>1/2$. As $d\to\infty$, \eqref{squeeze} gives $2\EI(W_p)\to\db(p\Vert1/2)$. By \eqref{witnesswerner} this proves sharpness of the factor multiplying $\EI$ in the first inequality of \eqref{mainbound}. With $p=1/2+x$, we have
\[
 \lim_{x\downarrow0}\ \lim_{d\to\infty}
 \frac{\EI(W_{1/2+x})}{\T(W_{1/2+x})^2}
 =\lim_{x\downarrow0}\frac{\db(1/2+x\Vert1/2)}{2x^2}
 =\frac1{\ln 2}.
\]
This proves optimality of \eqref{fullnorm}. Since the limit in the last display is finite, a uniform bound $\T\le C\EI^\nu$ with $\nu>1/2$ is also impossible.
\end{proof}

\section{Separation from squashed entanglement}\label{separation}
Squashed entanglement \cite{CW} is defined by
\[
 \Es(\rho_{AB})=\tfrac12\inf_{\xi_{ABE}:\,\xi_{AB}=\rho}I(A:B\mid E)_\xi.
\]
The identity
$\gap(\omega)=I(A:D\mid C)+I(C:B\mid D)+I(A:B\mid CD)$
implies $\EI\ge\Es$. Equality holds on pure states and on separable states. We quantify the separation on antisymmetric and noisy antisymmetric states.

\begin{corollary}\label{ratio}
The antisymmetric state satisfies
\begin{equation}\label{asymp}
 \EI(\alpha_d)-\Es(\alpha_d)\longrightarrow\tfrac12,\qquad
 \frac{\EI(\alpha_d)}{\Es(\alpha_d)}
 =\frac{\ln 2}{4}\,d+O(1).
\end{equation}
For each fixed $p\in(1/2,1)$, the full-rank states $W_p$ satisfy
\begin{equation}\label{noise}
 \lim_{d\to\infty}\EI(W_p)=\tfrac12\db(p\Vert1/2)>0,
 \qquad \Es(W_p)\le(2p-1)U_d,
\end{equation}
where $U_d=\log(1+2/d)$ for even $d$ and $U_d=\frac12\log((d+3)/(d-1))$ for odd $d$.
\end{corollary}

\begin{proof}
For clarity we include the upper bound of Christandl, Schuch and Winter \cite[Lemma 6]{CSW}. Use as extension the maximally mixed state on $\bigwedge^k\mathbb C^d$, with the first two systems observed and the rest conditioning. Each $j$-site marginal is the normalized projection onto $\bigwedge^j\mathbb C^d$ by antisymmetry and unitary invariance. Thus its entropy is $\log\binom dj$. Half the conditional mutual information is
\[
 \tfrac12\log\frac{\binom d{k-1}^2}{\binom d{k-2}\binom dk}
 =\tfrac12\log\frac{k(d-k+2)}{(k-1)(d-k+1)} .
\]
Taking $k=\lfloor d/2\rfloor+1$ gives $U_d$. Together with Wilde's lower bound \cite[Theorem 6.1]{PPT} this yields
\[
 \log(1+2/d)\le\Es(\alpha_d)\le U_d
 =\frac{2}{d\ln 2}+O(d^{-2}).
\]
The two bounds coincide for even $d$. Theorem~\ref{exact} gives \eqref{asymp}. Finally $W_p=(2p-1)\alpha_d+2(1-p)W_{1/2}$ for $p\ge1/2$. Use convexity of squashed entanglement, obtained by placing the mixture label in the conditioning register, and \eqref{squeeze}.
\end{proof}

\begin{remark}
The divergence of the ratio was proved in \cite{QHG}. The lower bound of linear order here only needs the upper bound $U_d$. The linear order can also be verified without \cite{PPT}. Partition the basis into disjoint pairs and possibly one singleton. When both parties project onto the same pair, the output is a singlet. The total probability is $\lfloor d/2\rfloor/\binom d2\ge1/d$. Average LOCC monotonicity \cite{CW} gives $\Es(\alpha_d)\ge1/d$. We use \cite{PPT} for the leading coefficient in \eqref{asymp}.
\end{remark}

\section{Entanglement and the acceptance probability}\label{applications}
A verifier with two unentangled witnesses has a binary acceptance effect $M$ whose maximum acceptance probability is $h(M)$. We write $h(M)\le s$, with $0<s<1$. A cheating input in the usual two-witness model can be entangled within each message but must be separable across the messages. We first allow a general state $\xi_{A^nB^n}$ to quantify the effect of relaxing the latter condition. Write
\[
 E=\EI(A^n:B^n)_\xi .
\]
This parameter concerns the submitted state itself. A model defined by a number of initially shared EPR pairs imposes a preparation constraint, as studied in \cite{DM}. The two constraints need not be equivalent.

\subsection{Mean acceptance}
\begin{proposition}\label{mean}
Let $\bar p$ be the mean acceptance probability of $M$ on a uniformly chosen matched pair $A_iB_i$, or on a uniformly chosen pair $A_iB_j$ with independent indices. For either rule
\begin{equation}\label{price}
 2E\ge n\dpb(\bar p\Vert s),\qquad
 \bar p\le s+\sqrt{(\ln 2)E/n}.
\end{equation}
\end{proposition}
\begin{proof}
For any permutation $\pi$, strong superadditivity and \eqref{firstbin} imply
\[
 2E\ge 2\sum_i\EI(A_i:B_{\pi(i)})_\xi
 \ge\sum_i\dpb(\tr M\xi_{A_iB_{\pi(i)}}\Vert s).
\]
Use the identity permutation for matched pairs. For independent indices average over all permutations. In both cases Jensen's inequality and \eqref{pinsker} give the result.
\end{proof}
For matched tests the first inequality is sharp at $s=1/2$ in the limit of growing local dimension. Take $M=P_-$ and $\xi=W_p^{\otimes n}$ in \eqref{squeeze}. For fixed $d$ and $p\ge p_d$, Theorem~\ref{exact} also identifies the exact cost $n\db(p\Vert q_d)/2$ for this particular test. Indeed, by convexity and \eqref{ssa}, the mean of the $n$ matched marginals has $\EI$ at most $E/n$.

\subsection{A threshold with arbitrary correlations}
Run $n$ copies of the binary measurement $\{M,I-M\}$ on matched pairs, using the product measurement, and let $K$ be the number of accepts. The scores need not be independent. Let $s<t\le1$ and put
\[
 P=\Pr_\xi\{K\ge nt\},\qquad
 R=\tfrac12\db(t\Vert s),\qquad r_n=2^{-nR}.
\]
\begin{theorem}[Threshold bound]\label{threshold}
For every state on the two messages,
\begin{equation}\label{tail}
 E\ge\dpb(P\Vert r_n),\qquad nRP\le E+h_2(P)\le E+1,
\end{equation}
where $h_2$ denotes binary entropy in bits. For separable messages one recovers Nilsson's bound $P\le r_n$ \cite[Theorem 1]{Nil}.
\end{theorem}
\begin{proof}
Let $Q$ be the effect of the threshold event. For $z\ge1$ the scalar bound $\mathbf{1}_{k\ge nt}\le z^{k-nt}$, applied to the individual outcome effects, gives
\[
 Q\le z^{-nt}X^{\otimes n},\qquad X=I+(z-1)M .
\]
The functional $g$ is monotone on positive operators since $0\le A\le B$ implies $A\otimes\bar A\le B\otimes\bar B$. By \eqref{pow} and $M^2\le M$,
\[
 g(Q)\le z^{-nt}g(X)^n\le z^{-nt}(1-s+sz^2)^{n/2}.
\]
Optimize with \eqref{dual} at $z^2$ to obtain $g(Q)\le r_n$. Equation~\eqref{secondbin} applied to the entire effect $Q$ gives the first assertion. If $P\ge r_n$, expand the divergence and drop the nonnegative term $-(1-P)\log(1-r_n)$. If $P<r_n$, then $h_2(P)\ge P\log(1/P)\ge nRP$, with the limiting convention at zero.
\end{proof}

At zero entanglement the first inequality in \eqref{tail} gives exponential decay. At sublinear entanglement the second gives vanishing acceptance probability. The distinction is necessary, since convex mixtures can concentrate entanglement in a fraction of the trials of the entire experiment.

\begin{theorem}[Optimal asymptotic tradeoff]\label{rate}
Fix $1/2<t\le1$ and $e\ge0$. Let $P_n^*(e,t)$ be the supremum of $\Pr\{K\ge nt\}$ over finite local dimensions, effects $M$ of product value at most $1/2$, and joint states with $\EI(A^n:B^n)\le ne$. Then
\begin{equation}\label{rateeq}
 \lim_{n\to\infty}P_n^*(e,t)
 =\min\left\{1,\frac{2e}{1-h_2(t)}\right\}.
\end{equation}
For the fixed effect $P_-$ in dimension $d$ the analogous limit is $\min\{1,2e/\db(t\Vert q_d)\}$ whenever $p_d\le t\le1$.
\end{theorem}
\begin{proof}
For the dimension-uniform upper bound take $s=1/2$ in \eqref{tail}. For the fixed effect, keep the exact value of $g(P_++zP_-)$ in the proof of Theorem~\ref{threshold}. The optimization in Theorem~\ref{exact} then gives $g(Q)\le 2^{-n\db(t\Vert q_d)/2}$ throughout the stated range.

For the lower bound take $M=P_-$ and $u>t$ when $t<1$, or $u=1$ when $t=1$. Define
\[
 b_{d,u}=\tfrac12\db(u\Vert q_d),\qquad
 \lambda=\min\{1,e/b_{d,u}\},\qquad
 \xi_n=\lambda W_u^{\otimes n}+(1-\lambda)\sigma^{\otimes n}
\]
with any separable $\sigma$. Convexity, additivity and \eqref{squeeze} give $\EI(\xi_n)\le ne$. On the first component the count is binomial with parameter $u$, so the threshold probability tends to one, and equals one for $u=t=1$. The lower limit is therefore at least $\lambda$. Send $u\downarrow t$ for $t<1$. This proves the fixed-effect claim. Sending $d\to\infty$ proves \eqref{rateeq}.
\end{proof}

The order of the limits in this construction permits fixed $d$ at each desired accuracy. The mixture is taken once for the entire $n$-pair state. Mixing separately at each position would give a different threshold probability. At $e=0$, the sharp exponential rate for unentangled inputs is already in \cite{Nil}.

\subsection{Entanglement created inside the verifier}\label{recordsec}
There is a related consequence with no entanglement shared initially. Suppose the Merlins send $\alpha_{CA^nR_0}\otimes\beta_{DB^nS_0}$. Arthur jointly measures $CD$, discards them and retains a classical record $Z$. Given $Z=z$, he may choose separate tests on the remaining pairs, each of product value at most $s$. Write $\rho^z$ for the conditional state before those tests and $\bar p$ for the mean score averaged over positions and outcomes. Then
\begin{equation}\label{record}
 H(Z)\ge I(R_0:S_0\mid Z)
 +2\sum_i\Ex_z\EI(A_i:B_i)_{\rho^z}
 \ge I(R_0:S_0\mid Z)+n\dpb(\bar p\Vert s).
\end{equation}
Indeed, write $X=A^nR_0$, $Y=B^nS_0$. Forgetting $Z$ leaves $XY$ product. Hence
\[
 I(X:Y\mid Z)=I(XY:Z)-I(X:Z)-I(Y:Z)\le H(Z),
\]
using that $Z$ is classical. On each branch, remove one tested pair at a time from the mutual information. Definition~\eqref{def} bounds each decrement from below by twice the corresponding $\EI$. The last term left is the mutual information of the two untested systems. Average and use \eqref{firstbin} and convexity of $\dpb$. Independent verifier coins may be conditioned on throughout. The record in \eqref{record} is internal to Arthur's computation.

\section{Unentangled proofs and parallel repetition}\label{qma}
For a fixed input, write $c$ and $s$ for the completeness and soundness bounds and $\delta=c-s>0$ for the gap. In $\Qt$ the two messages are unentangled. In a repetition they may have arbitrary internal correlations, subject to this same constraint across the two senders.

\subsection{Two routes to parallel repetition}
At $E=0$, Theorem~\ref{threshold} gives the dimension-independent soundness bound $2^{-n\db(t\Vert s)/2}$. For a YES instance, independent copies of a good product witness yield the usual lower-tail Chernoff estimate. Choosing $t=(s+c)/2$ gives exponentially small errors in $n\delta^2$. This argument uses the tensor theorem of \cite{Nil} directly.

For comparison we give a proof using only the square-root bound, strong superadditivity and $2\EI\le I$. This implements the implication proposed in \cite[Remarks 4.3, 4.7 and 4.9]{LW}. On a NO instance let $0<\gamma\le1-s$ and put
\[
 k=\left\lfloor\frac{n\gamma^2}{8\ln(4/\gamma)}\right\rfloor .
\]
We claim that $\Pr\{K\ge n(s+\gamma)\}\le\exp(-k\gamma/4)$. The case $k=0$ is immediate. By linearity take a product across the two messages. If a fixed prefix of tests succeeds with probability $p>0$, the conditional state $\tau$ of the remaining pairs satisfies $p\tau\le\alpha\otimes\beta$, where $\alpha\otimes\beta$ is their unconditional marginal. Therefore
\[
 2\EI(\tau)\le I(A_{\rm rem}:B_{\rm rem})_\tau
 \le D(\tau\Vert\alpha\otimes\beta)\le\log(1/p).
\]
The middle inequality follows by expanding the relative entropy. The last follows from operator monotonicity of the logarithm on the support, by regularization if necessary.

Choose a uniform random ordering of the pairs, and let $p_j$ be the probability that the first $j$ pass, averaged also over the ordering. The quadratic part of \eqref{price}, applied to a uniformly chosen remaining pair after a fixed prefix, bounds the next mean by $s+\sqrt{\ln(1/p)/(2(n-j))}$. Averaging with the posterior weights proportional to $p$ gives, for $p_j>0$,
\[
 \frac{p_{j+1}}{p_j}\le s+\sqrt{\frac{\ln(1/p_j)}{2(n-j)}}.
\]
Indeed, Jensen's inequality for the square root and $\Ex[p\ln(1/p)]\le p_j\ln(1/p_j)$ yield this expression. Since $k\le n\gamma/4$, while $j<k$ and $p_j>\exp(-n\gamma^2/4)$ the right side is at most $s+\gamma/2$. The $p_j$ decrease, so
\[
 p_k\le\max\{(s+\gamma/2)^k,\exp(-n\gamma^2/4)\}.
\]
On the threshold event, sampling without replacement makes the conditional probability of an all-success prefix at least $(s+3\gamma/4)^k$. This reasoning is classical because the measurements are on disjoint pairs. Divide the preceding bound by this factor. The first ratio is at most $\exp(-k\gamma/4)$, using $s+3\gamma/4\le1$. The second is at most $\exp(-n\gamma^2/8)$ by the choice of $k$. This proves the claim. This proof gives a weaker exponent and isolates the role of quantitative faithfulness.

\subsection{The sampling argument of Aaronson et al.}
The weak superadditivity property needed in \cite[Sect.~4]{ABDFS} holds for $\EI$ with constant one. Indeed, averaging \eqref{ssa} over all matchings gives
\[
 \EI(A^L:B^L)\ge\frac1L\sum_{i,j=1}^L\EI(A_i:B_j).
\]
We check the remaining issue in that argument, namely the entanglement generated on individual histories of sequential joint measurements.

Pad the two witnesses to $r\ge1$ qubits each. Begin with two arrays of $L$ blocks in a state separable across the arrays and discard each tested pair. After any positive-probability history of $j$ tests the remaining state is a mixture of vectors of Schmidt rank at most $2^{rj}$ across the two arrays. To see this, decompose the effect of the observed outcome as $\sum_\ell\prj{f_\ell}$. After tracing out the tested pair, the output is a sum of contractions with the bras $\bra{f_\ell}$. Each bra has at most $2^r$ product terms. Thus every pure component of rank $K$ gives components of rank at most $2^r K$. Induction from an initial product decomposition proves the claim. Convexity and the pure-state formula give a bound of $rj$ bits on the remaining $\EI$, even on rare histories.

For a desired error $2^{-b}$, choose
\[
 T=\left\lceil 8(b+1)/\delta^2\right\rceil,\qquad
 L=T+\left\lceil16Tr/\delta^2\right\rceil .
\]
In each of $T$ rounds independently sample one unused block from each message, test the pair and discard it. Accept at mean score at least $(c+s)/2$. Conditional on any preceding history, the expected score in round $j$ on a NO instance is at most
\[
 s+\sqrt{\frac{(\ln2)(j-1)r}{L-j+1}}\le s+\delta/4
\]
by \eqref{price}. Honest independent copies give conditional means at least $c$. For a bit $X$ of conditional mean $u$, the function $f(t)=\ln(1-u+u\exp t)-tu$ has second derivative at most $1/4$ and vanishing value and slope at zero. It is therefore at most $t^2/8$ at argument $t$. Iteration and the exponential Markov inequality bound either error by $\exp(-T\delta^2/8)\le2^{-b-1}$. Sampling indices by rejection from the next power of two, with at most $b+1+\lceil\log(2T)\rceil$ attempts per draw and rejection on timeout, adds at most $2^{-b-1}$ error by a union bound over $2T$ draws.

This supplies the amplification step of \cite[Theorem 35]{ABDFS} for an inverse-polynomial gap. The reduction of \cite[Theorem 36 and Corollary 37]{ABDFS} then yields $\Q(k)=\Qt$ for polynomially bounded $k\ge2$. We follow the arXiv numbering. This verifies the proposed strategy using $\EI$ and leaves their weak additivity conjecture for entanglement of formation untouched. The class equality itself is a theorem of Harrow and Montanaro \cite{HM}. No bound here forces the two parts of an unrestricted single witness to have small initial $\EI$.

\section{Further questions}
For $1/2<p<p_d$ we have not determined the exact value of $\EI(W_p)$. One can narrow the question of when the trivial extension is optimal. Let $u_d=1-q_d=(d+1)/(2d)$. Convexity on the segment from $W_{1/2}$ to $W_{u_d}$ gives, for $1/2\le p\le u_d$,
\[
 \EI(W_p)\le \frac{p-1/2}{u_d-1/2}\,\frac{\db(u_d\Vert q_d)}{2}
 = (p-1/2)\log\frac{1-q_d}{q_d}.
\]
The line is tangent to $\db(p\Vert q_d)/2$ at $u_d$. Strict convexity therefore rules out the trivial extension for $1/2\le p<u_d$. Thus any onset of an interval of equality extending up to $p=1$ must lie in $[u_d,p_d]$.

A second question is whether the logarithmic test bound \eqref{bridge}, optimized over $X$, characterizes $\EI$ on further families of states. An affirmative result would also give new exact costs for verification with a fixed effect.

\appendix
\section{The tensor-power identity}\label{app}
\subsection{Reduction to positive product matrices}
We give a proof of \eqref{pow} for the case used here. The main idea, due to Nilsson~\cite[Sects.~4--6]{Nil}, is to insert a common vector into many different blocks and bound the resulting Gram matrix. We spell out a version using a finite net for the weights and a limiting selection of sites. The latter uses the finite Ramsey theorem \cite{Ramsey} and an elementary proof of the required de Finetti representation. This appendix uses three parties solely to purify a bipartite test.

\smallskip\noindent\emph{From a positive operator to a vector.} For a vector $v$ in three laboratories define its product overlap
\[
 \varepsilon(v)=\max_{\norm{u_i}=1}
   |\langle u_1\otimes u_2\otimes u_3\mid v\rangle| .
\]
Choose a possibly unnormalized vector $v$ on $ABR$ with $\tr_R\prj v=X$. Once the first two unit vectors are fixed, optimizing the third gives the norm of the remaining vector on $R$. Thus $\varepsilon(v)^2=h(X)$. Purifying also the conjugate copy gives
\[
 g(X^{\otimes n})=\varepsilon(v^{\otimes n}\otimes\bar v^{\otimes n}),
\]
where each party groups its own $2n$ factors. The zero vector is trivial. Fix $v\ne0$, write $v_n=v^{\otimes n}$, and define $a_0=1$ and
\begin{equation}
 a_n=\max_{X_i\ge0,\ \norm{X_i}_2=1}
  \langle v_n|X_1\otimes X_2\otimes X_3|v_n\rangle .
 \label{an}
\end{equation}
Here $X_i$ acts on all $n$ sites of party $i$. The maximum exists by compactness and is positive by testing normalized identities.

\smallskip\noindent\emph{Why we may use positive matrices.} Pairing $v_n\otimes\bar v_n$ with local vectorizations gives, up to conjugation, $\langle v_n|\bigotimes_i Z_i|v_n\rangle$ with arbitrary unit Hilbert--Schmidt matrices $Z_i$. If $Z_i=U_iD_i$ is a polar decomposition, put $U=\bigotimes_i U_i$, $D=\bigotimes_i D_i$. Apply Cauchy--Schwarz to $D^{1/2}U^\dagger v_n$ and $D^{1/2}v_n$. The resulting expectations use the positive local matrices $U_iD_iU_i^\dagger$ and $D_i$, both of unchanged norm. By scaling,
\begin{equation}
 |\langle v_n|\bigotimes_i Z_i|v_n\rangle|
 \le a_n \prod_i\norm{Z_i}_2 .
 \label{abs}
\end{equation}
This proves $g(X^{\otimes n})=a_n$.

Product choices give $a_{n+m}\ge a_na_m$. To prove equality $a_n=a_1^n$ for every $n$, it suffices to show $\limsup_n a_n^{1/n}\le a_1$. Indeed $a_{jn}\ge a_n^j$ for all $j$. We will compare $a_n$ with $a_{n-k}$, first at fixed $k$ and then as $k\to\infty$.

\subsection{Weights for a block of sites}
Fix $k\ge1$. In each laboratory we need a positive weight on $k$ sites. Its inverse must have small expectation on products of two tensor powers. The construction below allows the two powers to come from different states. Let $d$ denote the dimension of a single site in this laboratory.

\smallskip\noindent\emph{A polynomial number of choices.} Take a finite set of densities $\sigma$ such that every density is within $1/(kd)$ of one of them in operator norm. In fixed dimension the set can have cardinality polynomial in $k$. For instance, subdivide a bounded cube of Hermitian coordinates with sufficiently fine mesh of order $1/k$ and take one density from each occupied cell. Adjoin the complex conjugates. For each point form
\[
 \tau_\sigma=\frac{\sigma+I/(kd)}{1+1/k},\qquad
 R=\sum_\sigma(\sqrt{\tau_\sigma})^{\otimes k},\qquad J=R^{-1}.
\]
Both $R$ and $J$ are real symmetric and positive definite. If $\alpha$ is any density, the nearest choice gives $\alpha\le(1+1/k)\tau_\sigma$, so
\[
 \alpha^{\otimes k}\le e\,\tau_\sigma^{\otimes k}.
\]
Each summand in $R$ is a tensor power of a positive matrix of Hilbert--Schmidt norm one.

\smallskip\noindent\emph{The inverse estimate.} For any two densities $\alpha,\beta$ we claim
\begin{equation}
 \langle\vecm J|\,\alpha^{\otimes k}\otimes\beta^{\otimes k}\,|\vecm J\rangle\le e^2.
 \label{net}
\end{equation}
Choose approximations for $\alpha$ and $\beta^{\mathsf T}$. Denote the corresponding summands in $R$ by $A$ and $B$. The transpose appears because the second leg of $\vecm J$ is the column index. The left side equals
\[
 \tr\big[\alpha^{\otimes k}J(\beta^{\mathsf T})^{\otimes k}J\big]
 \le e^2\tr A^2JB^2J .
\]
Since $A\le R$, inversion gives $J\le A^{-1}$ and $AJA\le A$. Likewise $BJB\le B$. Pairing $J^{1/2}A^2J^{1/2}$ and $J^{1/2}B^2J^{1/2}$ by Hilbert--Schmidt Cauchy--Schwarz yields
\[
 \tr A^2JB^2J\le
 \sqrt{\tr[(AJA)^2]\,\tr[(BJB)^2]}
 \le\sqrt{\tr A^2\,\tr B^2}=1.
\]
The penultimate inequality uses monotonicity of ordered eigenvalues for positive matrices. This proves \eqref{net} without assuming that the matrices in the net commute.

In the three laboratories write $R_i,J_i$ for these matrices and $P(k)$ for the product of the three set sizes. Expanding the product and using \eqref{an} at a single site gives
\begin{equation}
 \langle v_k|\bigotimes_i R_i|v_k\rangle\le P(k)a_1^k,\qquad P(k)^{1/k}\longrightarrow1.
 \label{weight}
\end{equation}

\subsection{Selecting sites without a symmetry assumption}
\begin{lemma}[Selection of sites]\label{select}
Consider a sequence of triples of states, one on $n$ sites in each laboratory, as $n\to\infty$. The local site dimensions are fixed. Along a subsequence one can select the same increasing list of sites in all three laboratories, with lengths tending to infinity, so that for each fixed $r$ the marginal on the first $r$ selected sites converges in each laboratory to a mixture of tensor powers $\Ex\theta^{\otimes r}$. The laws may differ across laboratories.
\end{lemma}
\begin{proof} At stage $j$, partition each space of $r$-site densities, $1\le r\le j$, into finitely many trace-norm cells of diameter at most $1/j$. Color each $r$-subset by its three cells, listing the sites in increasing order. The finite Ramsey theorem gives $j$ sites homogeneous for every $r\le j$ once $n$ is large enough. Indeed one applies the theorem successively to each subset size, choosing the required intermediate list lengths backwards. By compactness and diagonal extraction the joint marginal on the first $r$ selected sites converges in each laboratory for every $r$. Call the limits in one laboratory $\omega_r$. The marginal of $\omega_r$ on \emph{any} increasing $s$ positions is $\omega_s$ by homogeneity.

\smallskip\noindent\emph{Why ordered consistency gives powers.} Measure a fixed informationally complete POVM $(F_a)$ on each site of these limiting states. Choose its effects linearly independent over the reals. Such a POVM exists in dimension $d$ by taking the projectors on basis vectors and on $e_i+e_j,e_i+\mathrm{i}e_j$ for $i<j$, then conjugating by the inverse square root of their sum. Linear inversion sends every probability vector to a Hermitian matrix of trace one.

For a block $B$ of $\ell$ sites let $f_B(a)$ be the frequency of outcome $a$. For disjoint blocks $B,C$ of equal length, ordered consistency gives
\[
 \Ex(f_B(a)-f_C(a))^2
 =\frac{2}{\ell}\big[\Pr(a)-\Pr(a,a)\big].
\]
Here the probabilities on the right refer to one and two sites. For $r$ successive disjoint blocks, $\Pr(a_1,\ldots,a_r)=\Ex\prod_j f_{B_j}(a_j)$ exactly, by expanding the averages. Replace each block by the first one. The error tends to zero by the display and telescoping, since frequencies lie in $[0,1]$. Along a subsequence the first frequency vector converges in law to a random probability vector $p$ by compactness. Thus $\Pr(a_1,\ldots,a_r)=\Ex\prod_j p(a_j)$ for every $r$.

Let $\theta(p)$ be the linear reconstruction. To verify positivity, take any effect $H$ on one site. For each outcome string on $m$ further sites, the joint probability with $H$ is $\Ex[\tr H\theta(p)\prod_j p(a_j)]$, by expanding $H$ in the basis $F_a$. Weight these probabilities by a continuous nonnegative function of the empirical frequencies and sum. The law of large numbers for independent draws from $p$ and bounded convergence give $\Ex[\tr H\theta(p)\,f(p)]\ge0$ for every continuous $f\ge0$. Choose $f(p)=\max\{0,-\tr H\theta(p)\}$. A countable dense set of effects gives $\theta(p)\ge0$ almost surely. Inverting on all sites proves $\omega_r=\Ex\theta(p)^{\otimes r}$. \end{proof}

\subsection{Inserting the same vector in many blocks}
\noindent\emph{Conclusion of the proof of Lemma~\ref{two}.}
Fix $k$. Take a sequence of $n$ tending to infinity along which $a_n/a_{n-k}$ tends to its upper limit, allowing infinity initially. Write $D=\bigotimes_i X_i$ for a maximizing product in \eqref{an} for length $n$. Apply the selection lemma to the three pure states of the unit vectors $\vecm X_i$. A site now consists of the row and column registers of a single factor. In the construction of $J_i$ we use the original single-register dimension, since the reduced row and column states live in that dimension. Pass to the resulting subsequence.

For fixed $L$ use the first $kL$ selected sites to form $L$ disjoint blocks $S$ of size $k$. Write $J=\bigotimes_i J_i$ and $t=v_k$. Define maps from $k$ sites to $n$ sites by
\[
 V_S z=D^{1/2}(z_S\otimes(v_{n-k})_{S^c}),\qquad
 V=\frac1L\sum_S V_S ,
\]
placing all factors back in the original order. Every $V_S t$ is $D^{1/2}v_n$. Factor $Vt=(VJ^{1/2})(J^{-1/2}t)$ and bound the operator norm by the Hilbert--Schmidt norm. By \eqref{weight},
\begin{equation}
 a_n=\norm{Vt}^2\le\langle t|J^{-1}|t\rangle\,\tr JV^\dagger V
 \le\frac{P(k)a_1^k}{L^2}\sum_{S,T}|\tr J V_S^\dagger V_T|.
 \label{insert}
\end{equation}

\smallskip\noindent\emph{The off-diagonal terms.} For $S\ne T$, label the row indices on $S,T,(S\cup T)^c$ by $a,b,u$ respectively, with primed letters for columns. Within each laboratory define
\[
 (Z_i)_{bu,a'u'}=\sum_{a,b'}(J_i)_{b'a}(X_i)_{abu,a'b'u'} .
\]
In $\tr J V_S^\dagger V_T$ the remaining bra carries $v_k$ at $b$ and the ket carries $v_k$ at $a'$. Both carry the same $v_{n-2k}$ on the complement. Thus the scalar is $\langle v_{n-k}|\bigotimes_i Z_i|v_{n-k}\rangle$ after ordering the surviving sites. Equation \eqref{abs} bounds its modulus by $a_{n-k}\prod_i\norm{Z_i}_2$.

Because $J_i$ is real symmetric, $\norm{Z_i}_2^2$ is the expectation of $\prj{\vecm J_i}$ on the rows of $S$ and columns of $T$ in the pure state of $\vecm X_i$. These are disjoint sites. By Lemma~\ref{select} their limiting marginal is a mixture of $\alpha^{\otimes k}\otimes\beta^{\otimes k}$, where $\alpha,\beta$ are the row and column marginals of the same random site density. Thus \eqref{net} gives $\limsup_n\norm{Z_i}_2\le e$.

\smallskip\noindent\emph{The diagonal and the limits.} For $S=T$ the corresponding local contraction is
\[
 (Z_i)_{u,u'}=\sum_{a,a'}(J_i)_{a'a}(X_i)_{au,a'u'},
\]
where $u,u'$ now run over the whole complement of $S$. Its product expectation on $v_{n-k}$ again obeys \eqref{abs}. Cauchy--Schwarz gives $\norm{Z_i}_2\le\norm{J_i}_2\norm{X_i}_2=\norm{J_i}_2$. There are just $L$ diagonal terms. Divide \eqref{insert} by $a_{n-k}$ and take the upper limit to get
\[
 \limsup_n\frac{a_n}{a_{n-k}}\le P(k)a_1^k
 \left(e^3+\frac{\prod_i\norm{J_i}_2}{L}\right).
\]
Let $L\to\infty$ at fixed $k$. Eventually $a_n\le(e^3P(k)a_1^k+\delta)a_{n-k}$ for any $\delta>0$. Iterate in each residue class modulo $k$, take $n$-th roots, and send $\delta\downarrow0$. This gives $\limsup_n a_n^{1/n}\le(e^3P(k))^{1/k}a_1$. Let $k\to\infty$ and use supermultiplicativity to conclude $g(X^{\otimes n})=g(X)^n$ for the original positive test $X$. \hfill$\square$

\bigskip
\emph{Acknowledgement}---{Chatgpt Astra 6.3 is extensively used to generate this manuscript, for references collection, proof exploration, manuscript writing, and so on. D.Y. would like to thank Fernandao Brandao, Michal Horodecki, and Andreas Winter for valuable discussions on this topic a long time ago. D.Y. was supported by the National Natural Science Foundation of China (Grant No. 11875224), Guangdong Provincial Key Laboratory (Grant No. 2019B121203002), and the NFR Project (Grant No. ES564777). }


\begin{thebibliography}{99}
\small
\setlength{\itemsep}{2pt}
\bibitem{ABDFS}
Aaronson, S., Beigi, S., Drucker, A., Fefferman, B., Shor, P.:
The power of unentanglement. Theory Comput. \textbf{5}, 1--42 (2009). \ax{0804.0802}
\bibitem{BFT}
Berta, M., Fawzi, O., Tomamichel, M.:
On variational expressions for quantum relative entropies. Lett. Math. Phys. \textbf{107}, 2239--2265 (2017). \ax{1512.02615}
\bibitem{BT}
Berta, M., Tomamichel, M.:
Entanglement monogamy via multivariate trace inequalities. Commun. Math. Phys. \textbf{405}, 29 (2024). \ax{2304.14878}
\bibitem{CSW}
Christandl, M., Schuch, N., Winter, A.:
Entanglement of the antisymmetric state. Commun. Math. Phys. \textbf{311}, 397--422 (2012). \ax{0910.4151}
\bibitem{CW}
Christandl, M., Winter, A.:
\textquotedblleft Squashed entanglement\textquotedblright---an additive entanglement measure. J. Math. Phys. \textbf{45}, 829--840 (2004). \ax{quant-ph/0308088}
\bibitem{DM}
Della Schiava, A., Mataraarachchi, R.:
QMA(2) with limited shared entanglement. Preprint (2026). \ax{2609.39668}
\bibitem{HM}
Harrow, A.W., Montanaro, A.:
Testing product states, quantum Merlin--Arthur games and tensor optimization. J. ACM \textbf{60}, 3 (2013). \ax{1001.0017}
\bibitem{LW}
Lancien, C., Winter, A.:
Flexible constrained de Finetti reductions and applications. J. Math. Phys. \textbf{58}, 092203 (2017). \ax{1605.09013}
\bibitem{Nil}
Nilsson, W.:
Two tests at a time. Sharp repetition bounds for separable quantum inputs. Preprint (2026).
\href{https://certxiv.org/abs/certxiv:2612.00141v2}{certXiv:2612.00141v2}
\bibitem{QHG}
Qiu, X., Han, Y., Gu, J.:
Separating squashed entanglement from conditional entanglement of mutual information. Preprint (2026). \ax{2612.39274}
\bibitem{Ramsey}
Ramsey, F.P.:
On a problem of formal logic. Proc. Lond. Math. Soc. (2) \textbf{30}, 264--286 (1930)
\bibitem{Sion}
Sion, M.:
On general minimax theorems. Pac. J. Math. \textbf{8}, 171--176 (1958)
\bibitem{Werner}
Werner, R.F.:
Quantum states with Einstein--Podolsky--Rosen correlations admitting a hidden-variable model. Phys. Rev. A \textbf{40}, 4277--4281 (1989)
\bibitem{Wilde}
Wilde, M.M.:
Multipartite quantum correlations and local recoverability. Proc. R. Soc. A \textbf{471}, 20140941 (2015). \ax{1412.0333}
\bibitem{PPT}
Wilde, M.M.:
Squashed entanglement, PPT distillation, and the antisymmetric state. Preprint (2026).
\href{https://hexagonmath.org/2612.00097v1}{Hexagon:2612.00097v1}
\bibitem{YHW}
Yang, D., Horodecki, M., Wang, Z.D.:
An additive and operational entanglement measure: conditional entanglement of mutual information.
Phys. Rev. Lett. \textbf{101}, 140501 (2008). \ax{0804.3683}
\end{thebibliography}
\end{document}